\documentclass{elsarticle}
\usepackage{graphicx}%
\usepackage{multirow}%
\usepackage{amsmath,amssymb,amsfonts}%
\usepackage{amsthm}%
\usepackage{mathrsfs}%
\usepackage[title]{appendix}%
\usepackage{xcolor}%
\usepackage{textcomp}%
\usepackage{manyfoot}%
\usepackage{booktabs}%
\usepackage{algorithm}%
\usepackage{algorithmicx}%
\usepackage{algpseudocode}%
\usepackage{listings}%
\usepackage{verbatim}
\usepackage{enumitem}
 \usepackage{comment}
 \usepackage{amsmath}
 \usepackage{booktabs}
\usepackage{amssymb}
\graphicspath{{figures/}}
\newcommand{\ii}{\mathrm{i}}
\newcommand{\Rea}{\operatorname{Re}}
\newcommand{\Ima}{\operatorname{Im}}

\journal{}
\begin{document}

\begin{frontmatter}

\title{Continuous and discontinuous transitions to collective oscillations in the autocatalytic ant colony model}

\author[mymainaddress]{Jos\'e F.  Fontanari}

\address[mymainaddress]{Instituto de F\'{\i}sica de S\~ao Carlos,  Universidade de S\~ao Paulo,  13566-590 S\~ao Carlos,  S\~ao Paulo,  Brazil}

\begin{abstract}
In some ant species, bursts of activity are highly synchronized across the colony, although isolated workers exhibit no comparable rhythmic behavior. We revisit an autocatalytic model of this phenomenon in which active ants stimulate inactive ants to become active, while individuals that have ceased being active undergo a fixed rest period during which they cannot be reactivated. Combining an exact linear stability analysis with a nonlinear analysis of the periodic solutions, we uncover a rich phase diagram exhibiting both continuous and discontinuous transitions between stationary and rhythmic activity. The continuous and discontinuous transition lines meet tangentially at a generalized Hopf (Bautin) point, which marks the emergence of a region of coexistence and hysteresis. Within this region, colonies subject to identical individual behavioral rules can exhibit markedly different collective activity patterns depending on their previous history. In the absence of spontaneous activation, the model reduces to the susceptible-infectious-recovered-susceptible (SIRS) epidemic model with a fixed immunity period. We show that even arbitrarily weak spontaneous activation can qualitatively change the phase diagram, providing a mechanism for discontinuous transitions and coexistence between stationary endemic prevalence and recurrent epidemic outbreaks.
\end{abstract}

\end{frontmatter}

\section{Introduction}
\label{sec:intro}

Many instances of collective rhythmic behavior originate from interactions among individuals rather than from periodic external forcing. The familiar picture of interacting oscillators, each endowed with an intrinsic frequency, has led to a remarkably successful theory of synchronization \cite{kuramoto,strogatz}. However, a collective rhythm can also emerge in populations of excitable individuals that exhibit no sustained periodic activity in isolation. In ant colonies, for example, the activity of one worker can stimulate that of its nestmates, providing a natural mechanism for collective oscillations that does not rely on individual clocks.

Observations of ants belonging to the genera \textit{Leptothorax} and \textit{Temnothorax} reveal marked fluctuations in the proportion of active workers within the nest \cite{franks,cole,doering2022}. A large fraction of the colony may become active within a short interval, followed by a period of relatively low activity. The experimental observation that workers can stimulate their nestmates to become active and that isolated workers do not exhibit the periodicity observed at the colony level \cite{cole} suggests an endogenous, interaction-driven mechanism. The functional significance of these rhythms is less clear. For example, it has been proposed that synchronized activity facilitates movement through crowded nests \cite{doering2023}, but an investigation of the mobile oscillator model found no appreciable enhancement of spatial accessibility under synchronization \cite{fontanari2025}. The question of why synchronization might be advantageous is distinct from the question of how synchronization emerges. In the mobile oscillator model the rhythms are prescribed by the individual clocks, whereas the autocatalytic model addresses the latter question by allowing collective rhythms to emerge from stochastic transitions between activity states.

The autocatalytic ant colony model introduced by Goss and Deneubourg \cite{goss} has two essential ingredients. First, an active individual can stimulate an inactive nestmate to become active, resulting in an effective autocatalytic process. Second, after becoming inactive an individual cannot be reactivated during a refractory rest period. In addition, activatable individuals can become active spontaneously. The balance between autocatalytic activation and the delayed recovery of activatable individuals can generate a collective rhythm. In the well-mixed limit and for a large colony, the model is described by delay equations for the fractions of individuals in the different states \cite{silveira2024}. The model has also been extended to rest periods drawn anew from a probability distribution, with the finding that variability in the rest period can suppress the oscillatory instability \cite{silveira2024b}. These analyses primarily concerned the stability of the equilibrium and the existence of rhythmic solutions observed in time integrations. Linear stability, however, cannot determine whether an oscillatory instability gives rise to stable small-amplitude oscillations or whether finite-amplitude rhythmic activity can coexist with a linearly stable equilibrium.

The analogy between the collective activity of ants and epidemic dynamics was already noted by Cole~\cite{cole}. In the absence of spontaneous activation, the autocatalytic model reduces exactly to a susceptible-infectious-recovered-susceptible (SIRS) model~\cite{keeling2008} with a fixed immunity period:  the active, activatable, and refractory fractions correspond to the infectious, susceptible, and temporarily immune fractions, respectively. Spontaneous activation plays the role of an independent force of infection (infection from sources external to the modeled population). Hethcote \textit{et al.}~\cite{hethcote} showed analytically that a fixed immunity period, combined with an exponential distribution of infectious times, can destabilize the endemic equilibrium through a supercritical Hopf bifurcation \cite{kuznetsov}.
They also found coexistence of stationary and periodic solutions for a different immunity-time distribution. Gon\c{c}alves \textit{et al.}~\cite{goncalves} extended the SIRS framework to distributed infectious and immunity times and demonstrated how the distributions control the region of oscillatory instability. Collective rhythms in discrete stochastic phase models are likewise a subject of interest in statistical physics \cite{wood}. More generally, the three-state renewal formulation of globally coupled excitable units by Prager \textit{et al.}~\cite{prager} encompasses the model investigated here. They demonstrated supercritical and subcritical Hopf bifurcations for an Arrhenius-type excitation rate.

Here we concentrate on the simplest version of the model, in which every rest period has the same duration \cite{goss,silveira2024}. We show that the depletion and delayed recovery of activatable individuals are sufficient not only to produce collective oscillations but also to generate qualitatively different routes to their onset. The reduction to a scalar nonlinear equation allows us to obtain the exact Hopf boundary, calculate the amplitude coefficients, identify a generalized Hopf bifurcation (the Bautin point \cite{kuznetsov}), and continue both stable and unstable periodic solutions beyond the domain of validity of the local amplitude expansion. We use the amplitude of the oscillations of the active fraction as an order parameter, making explicit the analogy between continuous and discontinuous transitions in statistical physics. These transitions are dynamical bifurcations in the deterministic infinite-population limit.

A further result concerns the singular limit of weak spontaneous activation, which connects the ant colony model to the fixed-immunity SIRS model. Unlike the fixed-immunity epidemic model, whose endemic equilibrium loses stability at a single primary Hopf boundary as the immunity time increases at fixed contact rate \cite{hethcote}, the perturbed model recovers equilibrium stability for sufficiently long rest periods. We derive the divergence of this upper Hopf delay as spontaneous activation vanishes. A joint scaling of the rest period, the strength of autocatalysis, the active fraction, and time near the epidemic threshold leads to a limiting nonlinear equation with only two control parameters. We demonstrate that both the Hopf boundaries and the fold of periodic orbits approach those of this equation. Thus the limiting nonlinear phase diagram describes the crossover from the fixed-immunity SIRS model to a model with reentrant stability, including a region of stationary-periodic coexistence.

\section{The model and scalar reduction}
\label{sec:model}

Consider a well-mixed colony of $N$ individuals, each of which can be active, activatable inactive, or refractory inactive. An active ant becomes refractory at rate $\mu$ and stays refractory for a fixed time $\tau_{\rm phys}$. At the end of this time it becomes activatable, remaining inactive until spontaneously activated at rate $\alpha_{\rm phys}$ or activated by contact with an active nestmate at rate $\beta_{\rm phys}a(t)$, where $a(t)$ is the fraction of active individuals. Contacts are assumed to be randomly sampled from the colony. We restrict attention to the deterministic, infinite-population, well-mixed limit, in which demographic fluctuations are neglected. In what follows, time is measured in units of $\mu^{-1}$, so that $\tau=\mu\tau_{\rm phys}$, $\alpha=\alpha_{\rm phys}/\mu$ and $\beta=\beta_{\rm phys}/\mu$. Thus $\mu=1$ in all the equations and figures below.

Let $c(t)$ and $s(t)$ denote the fractions of activatable and refractory individuals, respectively. The fraction of active individuals obeys
\begin{equation}
\dot a(t)=-a(t)+[\alpha+\beta a(t)]c(t).
\label{eq:activity}
\end{equation}
Since all individuals that ceased being active during the preceding interval of length $\tau$ are refractory,
\begin{equation}
s(t)=\int_0^\tau a(t-v)\,dv.
\label{eq:refractory}
\end{equation}
This identity specifies the physically admissible refractory history (for arbitrary initial refractory ages it applies once a full rest period has elapsed). Using $a(t)+c(t)+s(t)=1$, we obtain the scalar nonlinear retarded equation
\begin{equation}
\dot a(t)=-a(t)+[\alpha+\beta a(t)]
\left[1-a(t)-\int_0^\tau a(t-v)\,dv\right].
\label{eq:scalar}
\end{equation}
The initial condition is a function on $[-\tau,0]$, not just the initial activity $a(0)$. We consider histories compatible with nonnegative fractions and with Eq.~(\ref{eq:refractory}). Equation~(\ref{eq:scalar}) makes explicit the positive activation feedback and the cumulative depletion of the population available for activation. In contrast to a model of coupled phase oscillators, no individual oscillator or natural frequency is assumed.

The correspondence with epidemiology is exact. Identifying $c=S$, $a=I$ and $s=R$, where $S,I,R$ denote susceptible, infectious and recovered fractions, respectively, Eq.~(\ref{eq:activity}) is the infection equation $\dot I=(\alpha+\beta I)S-I$ and Eq.~(\ref{eq:refractory}) expresses fixed-duration immunity after recovery. At $\alpha=0$ this is Eq.~(3.1) of Hethcote \textit{et al.}~\cite{hethcote} on the history manifold, in time units with mean infectious period equal to one.
In this interpretation $\beta$ is the basic reproduction number in the absence of the independent infection source. The zero-source model has the disease-free equilibrium $a^*=s^*=0$, $c^*=1$, stable for $\beta<1$ and unstable for $\beta>1$. At $\beta=1$ the linear eigenvalue vanishes; indeed, for $\beta\leq1$ and $\alpha=0$, Eq.~(\ref{eq:scalar}) gives $\dot a\leq-a^2$ for nonnegative physical histories, so the active fraction tends to zero. For $\beta>1$ there is also the endemic equilibrium
\begin{equation}
a^*=\frac{\beta-1}{\beta(1+\tau)},\qquad
c^*=\frac{1}{\beta},\qquad s^*=\tau a^* .
\label{eq:epidemic_eq}
\end{equation}
The spontaneous activation term removes the absorbing inactive state. In the following we consider $\alpha>0$ unless otherwise stated.

For $\alpha>0$ and $\beta\geq0$ there is a unique physical equilibrium. Writing $a^*$ for the stationary active fraction, we have $s^*=\tau a^*$, $c^*=a^*/(\alpha+\beta a^*)$, and hence
\begin{equation}
\beta(1+\tau)(a^*)^2+
[1+\alpha(1+\tau)-\beta]a^*-\alpha=0 .
\label{eq:equilibrium}
\end{equation}
For $\beta>0$ the two roots have opposite signs and the positive root is physical; for $\beta=0$ the equation is linear. It is convenient to introduce the equilibrium activation rate
\begin{equation}
q=\alpha+\beta a^*,\qquad d=\frac{\alpha}{q}.
\label{eq:qd}
\end{equation}
From the normalization condition we can express the equilibrium and the control parameter as
\begin{equation}
\begin{aligned}
a^*&=\frac{1}{1+\tau+1/q},\\
\beta&=(q-\alpha)(1+\tau+1/q).
\end{aligned}
\label{eq:betaq}
\end{equation}
For fixed $\alpha$ and $\tau$, the latter relation is strictly increasing for $q\geq\alpha$. It can be inverted explicitly:
\begin{equation}
q=\frac{z+\sqrt{z^2+4\alpha(1+\tau)}}{2(1+\tau)},\qquad
z=\beta-1+\alpha(1+\tau).
\label{eq:qeq}
\end{equation}
These expressions permit us to use $(q,\tau)$ instead of $(\beta,\tau)$ for the stability analysis.

Writing $a(t)=a^*+x(t)$ and defining the linear history operator
\begin{equation}
\mathcal H x(t)=x(t)+\int_0^\tau x(t-v)\,dv,
\label{eq:H}
\end{equation}
we obtain the exact perturbation equation
\begin{equation}
\dot x(t)=-d x(t)-q\mathcal H x(t)-\beta x(t)\mathcal H x(t).
\label{eq:pert}
\end{equation}
In particular, the only nonlinearity in the perturbation equation is quadratic. This simplification is crucial for the analysis of the nonlinear oscillations.

\section{Exact linear stability boundary}
\label{sec:linear}

The linearization of Eq.~(\ref{eq:pert}) with $x(t)\propto\exp(\lambda t)$ yields the characteristic equation $D(\lambda)=0$, where
\begin{equation}
\begin{aligned}
D(\lambda)&=\lambda+d+qK(\lambda),\\
K(\lambda)&=1+\frac{1-e^{-\lambda\tau}}{\lambda},
\qquad K(0)=1+\tau.
\end{aligned}
\label{eq:characteristic}
\end{equation}
For $\alpha>0$, or on the positive endemic branch at $\alpha=0$, we have $D(0)=d+q(1+\tau)>0$, so that zero is not an eigenvalue. Multiplication by $\lambda$ yields the equivalent characteristic equation for nonzero
$\lambda$,
\begin{equation}
F(\lambda)=\lambda^2+X\lambda+q(1-e^{-\lambda\tau})=0,
\qquad X=q+d.
\label{eq:F}
\end{equation}
The root $\lambda=0$ of Eq.~(\ref{eq:F}) is spurious. 
We therefore use Eq.~(\ref{eq:characteristic}) for numerical eigenvalue calculations and Eq.~(\ref{eq:F}) for the analytical determination of nonzero imaginary eigenvalues.

Since $D(\lambda)>0$ for real $\lambda\geq 0$, instability cannot result from a positive real eigenvalue. For a pair of purely imaginary eigenvalues, $\lambda=\pm\ii\omega$ with $\omega>0$, Eq.~(\ref{eq:F}) yields
\begin{equation}
\begin{aligned}
\omega^2&=q[1-\cos(\omega\tau)],\\
X\omega&=-q\sin(\omega\tau).
\end{aligned}
\label{eq:realimag}
\end{equation}
Squaring and adding the sine and cosine conditions, then retaining the required phase, gives
\begin{equation}
\begin{aligned}
\omega(q)&=\sqrt{2q-(q+\alpha/q)^2},\\
\tau_n(q)&=\frac{2n\pi-2\arctan[\omega(q)/X]}{\omega(q)},\\
\beta_n(q)&=(q-\alpha)[1+\tau_n(q)+1/q],
\qquad n=1,2,\ldots .
\end{aligned}
\label{eq:hopf}
\end{equation}
These are exact parametric expressions for all the Hopf candidates with $q\geq\alpha$ and $\omega^2(q)>0$. The sine condition in Eq.~(\ref{eq:realimag}) selects the phases in Eq.~(\ref{eq:hopf}); using only one of the trigonometric equations after eliminating an unknown can admit spurious roots \cite{silveira2024}.

The role of the first crossing branch follows by continuity in $\tau$,
without inspecting the infinite spectrum numerically. Let $N(\tau)$ be
the number of roots (with multiplicity) of
$D(\lambda,\tau)=\lambda+d+q\bigl(1+\int_0^\tau e^{-\lambda v}\,dv\bigr)$
in $\Rea\lambda>0$ during an auxiliary sweep holding $q>0$,
$d=\alpha/q\geq 0$, and $X=d+q>0$ fixed. At $\tau=0$,
$D(\lambda,0)=\lambda+X$ has the sole eigenvalue $\lambda=-q-d<0$, so
$N(0)=0$. For $\tau\geq 0$ and $\Rea\lambda\geq 0$, Eq.~(\ref{eq:F})
reads $\lambda^2+X\lambda+q=qe^{-\lambda\tau}$ with
$|e^{-\lambda\tau}|\leq 1$; thus $|\lambda^2+X\lambda+q|\leq q$, and
the reverse triangle inequality $|\lambda|^2-X|\lambda|-2q\leq 0$
confines every closed-right-half-plane root to the $\tau$-independent
disk $|\lambda|\leq R\equiv(X+\sqrt{X^2+8q})/2$. Moreover, the extraneous root $\lambda=0$ of
Eq.~(\ref{eq:F}) is never a root of $D$, since
$D(0,\tau)=X+q\tau>0$. Because $D(\lambda,\tau)$ is entire in $\lambda$
and continuous in $(\lambda,\tau)$ down to $\tau=0$, it is nonvanishing
on the boundary of $\{|\lambda|\leq R',\,\Rea\lambda\geq 0\}$ (for any
$R'>R$) throughout any $\tau$-interval free of nonzero imaginary roots;
Rouch\'e's theorem \cite{ahlfors1979}  therefore keeps $N(\tau)$ constant on such intervals.

Changes in $N(\tau)$ thus occur only at conjugate pairs
$\lambda=\pm i\omega$ ($\omega>0$) satisfying Eq.~(\ref{eq:realimag}).
If $2q-X^2\leq 0$, no positive $\omega$ exists and $N(\tau)=0$ for all
$\tau\geq 0$. Otherwise, there is a unique frequency
$\omega=\sqrt{2q-X^2}$, reached at strictly increasing delays
$0<\tau_1(q)<\tau_2(q)<\cdots$ spaced by $2\pi/\omega$. Implicit
differentiation of Eq.~(\ref{eq:F}) at fixed $q$ with
$qe^{-\lambda\tau}=\lambda^2+X\lambda+q$ gives
$\left.(d\lambda/d\tau)^{-1}\right|_q=-(2\lambda+X)/[\lambda(\lambda^2+X\lambda+q)]-\tau/\lambda$.
At $\lambda=i\omega$, the term $-\tau/(i\omega)$ is purely imaginary,
and Eq.~(\ref{eq:realimag}) gives $|(i\omega)^2+iX\omega+q|=q$ and
$X^2-2q=-\omega^2$, yielding
\begin{equation}
\left.\Rea\left[\left(\frac{d\lambda}{d\tau}\right)^{-1}\right]\right|_{q}
=\frac{X^2-2q+2\omega^2}{q^2}
=\frac{\omega^2}{q^2}>0 .
\label{eq:crossing}
\end{equation}
Because this real part is finite and strictly positive, each crossing
is simple and moves transversely from left to right
($\left.\Rea(d\lambda/d\tau)\right|_q=|d\lambda/d\tau|^2\omega^2/q^2>0$),
raising $N(\tau)$ in steps of two ($0\to 2\to 4\to\cdots$).

In the $(q,\tau)$ parametrization, the equilibrium is
linearly asymptotically stable if and only if
\begin{equation}
\begin{cases}
2q-X^2\leq0, & \text{for any }\tau,\\
\tau<\tau_1(q), & \text{if }2q-X^2>0.
\end{cases}
\label{eq:stabilitycriterion}
\end{equation}
Higher branches ($n\geq2$) never restore stability.
Along a physical slice of fixed $\alpha$ and $\beta$,
however, varying $\tau$ simultaneously shifts $q$ via
Eq.~(\ref{eq:qeq}), allowing the equilibrium to lose
and subsequently recover stability.

Finally, $X^2<2q$ rearranges via $X=\alpha/q+q$ to
$\alpha<\sqrt{2}\,q^{3/2}-q^2\equiv f(q)$. Since
$f'(q)=q^{1/2}(\tfrac{3\sqrt{2}}{2}-2q^{1/2})$ vanishes uniquely on
$q>0$ at $q=9/8$ (changing sign from $+$ to $-$), the global maximum is
$f(9/8)=27/64$. Thus $\alpha<27/64$ is necessary for a Hopf instability
of the equilibrium for any $\beta$ and $\tau$, without ruling out
finite-amplitude attractors for $\alpha\geq 27/64$.

\subsection{The epidemic limit and singular restoration of stability}
\label{sec:epidemic_stability}

At $\alpha=0$ on the endemic branch, $d=0$, $q=(\beta-1)/(1+\tau)$, and Eq.~(\ref{eq:hopf}) reduces to the imaginary-root curves of the fixed-immunity SIRS model \cite{hethcote}. Writing $\delta=\beta-1>0$, the primary curve is
\begin{equation}
\begin{aligned}
\omega_0(q)&=\sqrt{q(2-q)},\\
\tau_0(q)&=\frac{\pi+2\arctan\sqrt{q/(2-q)}}{\sqrt{q(2-q)}},\\
\delta_0(q)&=q+\left[\pi+2\arctan\sqrt{q/(2-q)}\right]
\sqrt{\frac{q}{2-q}},\quad 0<q<2 .
\end{aligned}
\label{eq:sirs_hopf}
\end{equation}
The function $\delta_0(q)$ increases strictly from zero to infinity. Because $q=\delta/(1+\tau)$ decreases monotonically with $\tau$ at fixed $\delta>0$, the primary boundary is crossed exactly once: the endemic equilibrium loses stability at $\tau=\tau_0$ and never regains it on further increasing $\tau$. Equation~(\ref{eq:crossing}) ensures that higher imaginary-root curves do not restore stability. Theorem 3.1 of Hethcote \textit{et al.}~\cite{hethcote} establishes that the periodic orbit emerging at the primary bifurcation is locally asymptotically stable, i.e., the Hopf bifurcation is supercritical. In particular, as the epidemic threshold is approached from above,
\begin{equation}
\tau_0(\beta)\sim\frac{\pi^2}{2(\beta-1)},
\qquad \beta\to1^+.
\label{eq:sirs_asymptotic}
\end{equation}
This follows from $\tau_0(q)\sim\pi/\sqrt{2q}$ and $\delta_0(q)\sim\pi\sqrt{q/2}$. The oscillation period at this Hopf point is asymptotic to twice the immunity time.

For any $\alpha>0$, by contrast, $q\to\alpha$ as $\tau\to\infty$ at fixed $\beta$ [Eq.~(\ref{eq:qeq})], so $2q-(q+\alpha/q)^2\to-1-\alpha^2<0$ and the equilibrium eventually becomes stable. Hence for fixed $\beta>1$ and sufficiently small positive $\alpha$ there must be an upper stability boundary in addition to the one continuing the epidemic Hopf boundary. Its divergence can be obtained analytically. Let $q_-(\alpha)$ be the smaller positive root of $2q=(q+\alpha/q)^2$. Then
\begin{equation}
q_-(\alpha)\sim2^{-1/3}\alpha^{2/3}.
\end{equation}
On the upper primary Hopf boundary, $q_H/q_-(\alpha)\to1$ as $\alpha\to0^+$ at fixed $\delta>0$. To see this, set $q=\alpha^{2/3}Q$. For $Q>2^{-1/3}$ fixed, the Hopf delay is of order $\alpha^{-1/3}$ and the corresponding $\delta$ vanishes as $\alpha^{1/3}$, according to Eq.~(\ref{eq:hopf}). Attaining a fixed positive $\delta$ on the small-$q$ branch instead requires approaching the lower endpoint of the admissible frequency interval, where the Hopf delay diverges. Using the exact equilibrium relation $\delta=(q_H-\alpha)(1+\tau_H)-\alpha/q_H$, we obtain
\begin{equation}
\tau_H(\beta,\alpha)\sim
2^{1/3}(\beta-1)\alpha^{-2/3}
\quad(\alpha\to0^+,\ \beta>1\ \text{fixed}).
\label{eq:upper_sirs}
\end{equation}
The lower-delay Hopf point converges to its SIRS value at fixed $\beta$. On the upper-delay branch, $\omega_H\tau_H\to2\pi$ and the period is asymptotic to $\tau_H$. Thus evaluating the dynamics at zero spontaneous activation and taking the weak-source limit in a region of diverging rest periods are not equivalent. The fixed-positive-$\delta$ result in Eq.~(\ref{eq:upper_sirs}) is distinguished from the joint limit $\delta=O(\alpha^{1/3})$ studied in Sec.~\ref{sec:universal}.

\begin{figure}[tbp]
\centering
\includegraphics[width=\linewidth]{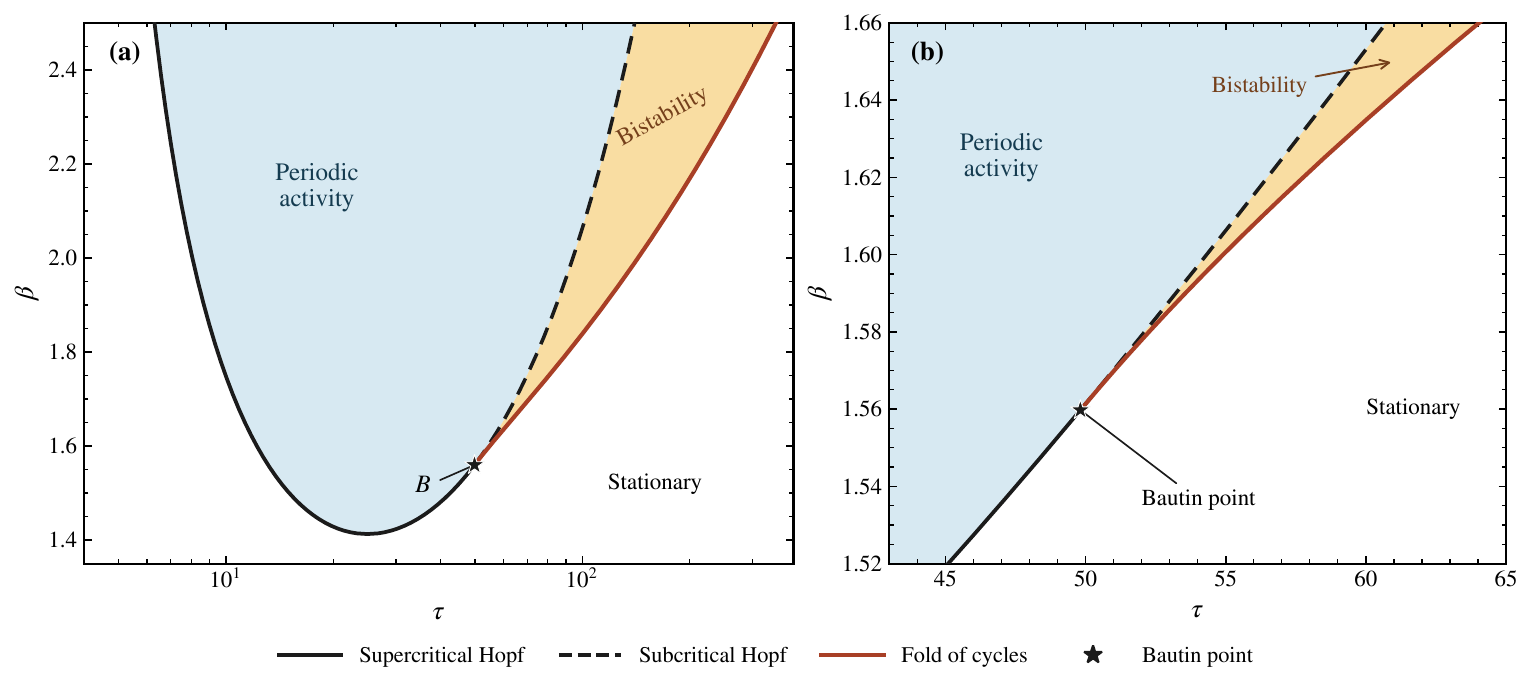}
\caption{Nonlinear phase diagram in the $(\tau,\beta)$ plane for $\alpha=0.002$ (time units $\mu^{-1}$). (a) Primary Hopf and fold-of-cycles boundaries; note the logarithmic horizontal scale. (b) Magnification around the Bautin point $B$. The solid and dashed black curves are the supercritical and subcritical portions of the first Hopf branch [Eq.~(\ref{eq:hopf})], respectively; the solid red curve is the fold of periodic orbits computed from Eq.~(\ref{eq:fourier}). The blue region is the region of primary periodic activity with unstable equilibrium; the amber region is the region of stationary-periodic coexistence associated with the fold. The diagram tracks the primary periodic branch and does not assert the absence of other attractors.}
\label{fig:phase}
\end{figure}

Figure~\ref{fig:phase} illustrates the exact primary instability boundary for $\alpha=0.002$, the value used in the nonlinear analysis in the next sections. The minimum of $\beta_1(q)$ occurs at $\beta_{\min}=1.412850$ and $\tau=24.926785$. Above this value of $\beta$, in the parameter range displayed, there are two distinct delays, which we denote by $\tau_L(\beta)$ and $\tau_H(\beta)$, with $\tau_L<\tau_H$. Between these delays the equilibrium is linearly unstable. For smaller and larger delays the equilibrium is linearly stable. The nonlinear nature of the transitions at these boundaries is not determined by the linear theory.

\section{Nonlinear bifurcations and coexistence}
\label{sec:nonlinear}

\subsection{Amplitude expansion at the Hopf boundary}

To determine the criticality of the Hopf bifurcation we exploit the simple quadratic structure of Eq.~(\ref{eq:pert}). For a periodic solution of angular frequency $\Omega$, we write
\begin{equation}
\begin{aligned}
x(t)&=\sum_{n=-\infty}^{\infty} x_n e^{\ii n\Omega t},
\qquad x_{-n}=\overline{x_n},\\
x_1&=x_{-1}=r\geq0 ,
\end{aligned}
\label{eq:series}
\end{equation}
where the phase is chosen so that the first Fourier coefficient is real and nonnegative. Substituting Eq.~(\ref{eq:series}) into the full nonlinear equation gives
\begin{equation}
D(\ii n\Omega)x_n+
\beta\sum_{j=-\infty}^{\infty} x_{n-j}K(\ii j\Omega)x_j=0.
\label{eq:fourier}
\end{equation}
The mean and higher harmonics are slaved to the fundamental close to Hopf. In the following, all the characteristic functions in the amplitude coefficients are evaluated at the Hopf point $(q,\tau_1(q))$, with $\ell=\ii\omega(q)$, $K_n=K(n\ell)$ and $D_n=D(n\ell)$.

At second order, $x_0=h_0 r^2+O(r^4)$ and $x_2=h_2 r^2+O(r^4)$, where
\begin{equation}
h_0=-\frac{2\beta\Rea K_1}{D_0},
\qquad h_2=-\frac{\beta K_1}{D_2}.
\label{eq:h02}
\end{equation}
The solvability condition for the fundamental harmonic at cubic order gives the complex coefficient
\begin{equation}
C_3=-\frac{\beta[(K_0+K_1)h_0+(K_2+\overline{K_1})h_2]}{D'(\ell)}.
\label{eq:cubic}
\end{equation}
Here a prime denotes differentiation with respect to the complex argument, so that $D'(\ell)=1+qK'(\ell)$. The factor $D'(\ell)$ accounts for the dispersive response of the history operator to the change of the fundamental exponent from its critical value.

Equation~(\ref{eq:fourier}) concerns periodic solutions only: $r$ is a constant and the corresponding oscillation frequency is $\Omega$. To establish the local dynamical significance of the solvability coefficient $C_3$, we return to Eq.~(\ref{eq:pert}) and allow the fundamental harmonic to have a slowly varying complex amplitude $Z(t)$. Near a simple primary Hopf point, after the noncritical modes have decayed (or on the local center manifold), we write to second order
\[
\begin{aligned}
x(t)={}&Z(t)e^{\ii\omega t}+\overline{Z(t)}e^{-\ii\omega t}
+h_0|Z(t)|^2\\
&+h_2 Z(t)^2 e^{2\ii\omega t}
+\overline{h_2 Z(t)^2}e^{-2\ii\omega t}
+O(|Z|^3).
\end{aligned}
\]
Here $\omega$ is the frequency at the reference Hopf point and $|Z|$ is small. The phase of $Z$ allows the frequency to change as well as the magnitude of the oscillations. In the usual weakly nonlinear scaling near an ordinary Hopf bifurcation, the detuning is of order $|Z|^2$ and $\dot Z$ is of order $|Z|^3$. Inserting the modulated fundamental into the linear history operator gives
\[
\mathcal H[Z(t)e^{\ell t}]
=e^{\ell t}\left[K(\ell)Z(t)+K'(\ell)\dot Z(t)+\cdots\right],
\]
as follows by expanding $Z(t-v)$ in the history integral. Thus the coefficient of $\dot Z$ in the linear part of Eq.~(\ref{eq:pert}), written with all terms on the left-hand side, is precisely $D'(\ell)$. Let $\lambda=u+\ii\omega_\lambda$ denote the complex eigenvalue continuing $\ell$ at nearby control parameters. Since $D(\lambda)=0$, the constant part of the fundamental linear term is $D(\ell)Z\simeq-D'(\ell)(\lambda-\ell)Z$. The leading nonlinear contribution at the fundamental frequency is
\[
\beta[(K_0+K_1)h_0+(K_2+\overline{K_1})h_2]Z|Z|^2.
\]
Solving the fundamental balance for the slow time derivative therefore gives
\[
\dot Z=(\lambda-\ell)Z+C_3Z|Z|^2+\cdots,
\]
with exactly the coefficient obtained in Eq.~(\ref{eq:cubic}). The omitted terms include higher amplitude orders and the smooth changes of the nonlinear coefficients with the control parameters.

Writing $Z(t)=\rho(t)e^{\ii\phi(t)}$ yields the local radial normal form \cite{kuznetsov,hale}
\begin{equation}
\dot\rho=\rho[u+g\rho^2+h\rho^4+\cdots],
\label{eq:amplitude}
\end{equation}
where $g=\Rea C_3$ on the Hopf curve and $h$ denotes the real quintic coefficient, of particular importance when $g=0$. In the same normalization the phase equation starts as $\dot\phi=\omega_\lambda-\omega+\Ima C_3\rho^2+\cdots$. The radius $\rho(t)$ is a dynamical variable of the reduced equation, whereas $r$ in Eq.~(\ref{eq:series}) specifies a periodic orbit. For a nonzero stationary radius $\rho_*$, the leading-order identification is $r\sim\rho_*$ as $\rho_*\to0$: the phase varies uniformly, and the trajectory is periodic rather than stationary in $x(t)$. Higher-order coordinate corrections do not affect the leading amplitude laws. At a zero of $g$ the leading real quintic coefficient is obtained from the fifth-order fundamental balance, accounting for the cubic frequency shift (ref{app:quintic}). The radial equation governs the slow growth or decay of small-amplitude oscillations.

The same leading amplitude relation follows directly from Eq.~(\ref{eq:fourier}) without introducing a transient dynamics: at cubic order its fundamental balance gives $\ii\Omega-\lambda\simeq C_3 r^2$, and taking the real part gives $u+gr^2\simeq0$. The advantage of Eq.~(\ref{eq:amplitude}) is that it also specifies radial stability. In particular, $g<0$ corresponds to a locally stable small-amplitude periodic branch for $u>0$ (supercritical Hopf), whereas $g>0$ corresponds to an unstable small-amplitude periodic branch for $u<0$ (subcritical Hopf).

For $\alpha=0.002$, the lower-delay portion of the primary Hopf boundary is supercritical in the parameter range displayed in Fig.~\ref{fig:phase}. The higher-delay portion changes from supercritical to subcritical at the zero of Eq.~(\ref{eq:cubic}). We find
\begin{equation}
\begin{aligned}
q_B&=0.0155468648141,\\
\beta_B&=1.55974686708,\\
\tau_B&=49.8154600265,\\
\omega_B&=0.101503329472.
\end{aligned}
\label{eq:bautin}
\end{equation}
At this point,
\begin{equation}
h_B=\Rea C_5=-1.66210349\times10^6<0.
\label{eq:hB}
\end{equation}
Moreover, the derivative of $g$ along the upper Hopf curve with respect to $\beta$ at $B$ is $g'_B=693.693$, and the derivative of $u$ with respect to $\tau$ at fixed $\beta$ is $\chi_B=-1.8507105\times10^{-4}$. The latter derivative follows by implicit differentiation of Eq.~(\ref{eq:characteristic}) at fixed $\beta$, namely
\begin{equation}
\chi_B=\Rea\left[-\frac{qe^{-\ell\tau}+q_\tau[K(\ell)-\alpha/q^2]}{D'(\ell)}\right]_{B},
\quad q_\tau=-\frac{q-\alpha}{1+\tau+\alpha/q^2}.
\label{eq:chi}
\end{equation}
Thus the cubic coefficient changes sign nondegenerately, the eigenvalue crosses the imaginary axis transversely, and the quintic coefficient is nonzero. These are the local conditions for a generalized Hopf (Bautin) bifurcation \cite{kuznetsov}.

The consequences can be seen explicitly from the quintic truncation of Eq.~(\ref{eq:amplitude}). For $g>0$ and $h<0$ the nonzero stationary radii satisfy $u+g\rho^2+h\rho^4=0$. There are two positive radii for $g^2/(4h)<u<0$. The larger one is radially stable while the smaller one is unstable. They coalesce at
\begin{equation}
\rho_F^2=-\frac{g}{2h},\qquad u_F=\frac{g^2}{4h}<0 .
\label{eq:normalfold}
\end{equation}
The stable equilibrium $\rho=0$ coexists with the larger-radius periodic solution in this interval. Since $\chi_B<0$, the fold is on the larger-delay side of the subcritical Hopf curve, and its local separation from that curve is predicted to be
\begin{equation}
\tau_F(\beta)-\tau_H(\beta)=
\frac{(g'_B)^2}{4h_B\chi_B}(\beta-\beta_B)^2
+o[(\beta-\beta_B)^2].
\label{eq:foldtangent}
\end{equation}
The coefficient calculated from the local theory is $391.09$. For comparison, the continuation value of $[\tau_F-\tau_H]/(\beta-\beta_B)^2$ is $390.90$ at $\beta=1.560$ (Fig.~\ref{fig:phase}). This agreement verifies the quadratic tangency of the fold and Hopf curves at $B$ without imposing the normal-form approximation on the numerical determination of the fold.

\subsection{Continuation of periodic solutions}

We now determine the full periodic solutions away from the immediate neighborhood of Hopf. Equation~(\ref{eq:fourier}) is truncated at harmonics $-M\leq n\leq M$ and solved for $x_0$, the real and imaginary parts of $x_n$ for $2\leq n\leq M$, the delay $\tau$ and frequency $\Omega$, at prescribed $\beta$ and first harmonic $r$. The nonlinearity is evaluated by the discrete convolution of Fourier coefficients, without replacing it by a polynomial in the small amplitude. Continuation is initialized from the Hopf expansion and the number of harmonics is increased as needed to resolve the increasingly sharp bursts of activity. We locate the fold of cycles by continuing the relevant branch in $r$ and finding the local maximum of $\tau(r)$ at fixed $\beta$. For the phase diagram in Fig.~\ref{fig:phase}, the largest calculation retained $313$ positive harmonics. The zero-amplitude endpoint of the fold curve is determined by Eq.~(\ref{eq:bautin}). This calculation gives the red curve in Fig.~\ref{fig:phase}, which extends far beyond the narrow region where the quintic approximation is quantitatively accurate.

\begin{figure}[tbp]
\centering
\includegraphics[width=\linewidth]{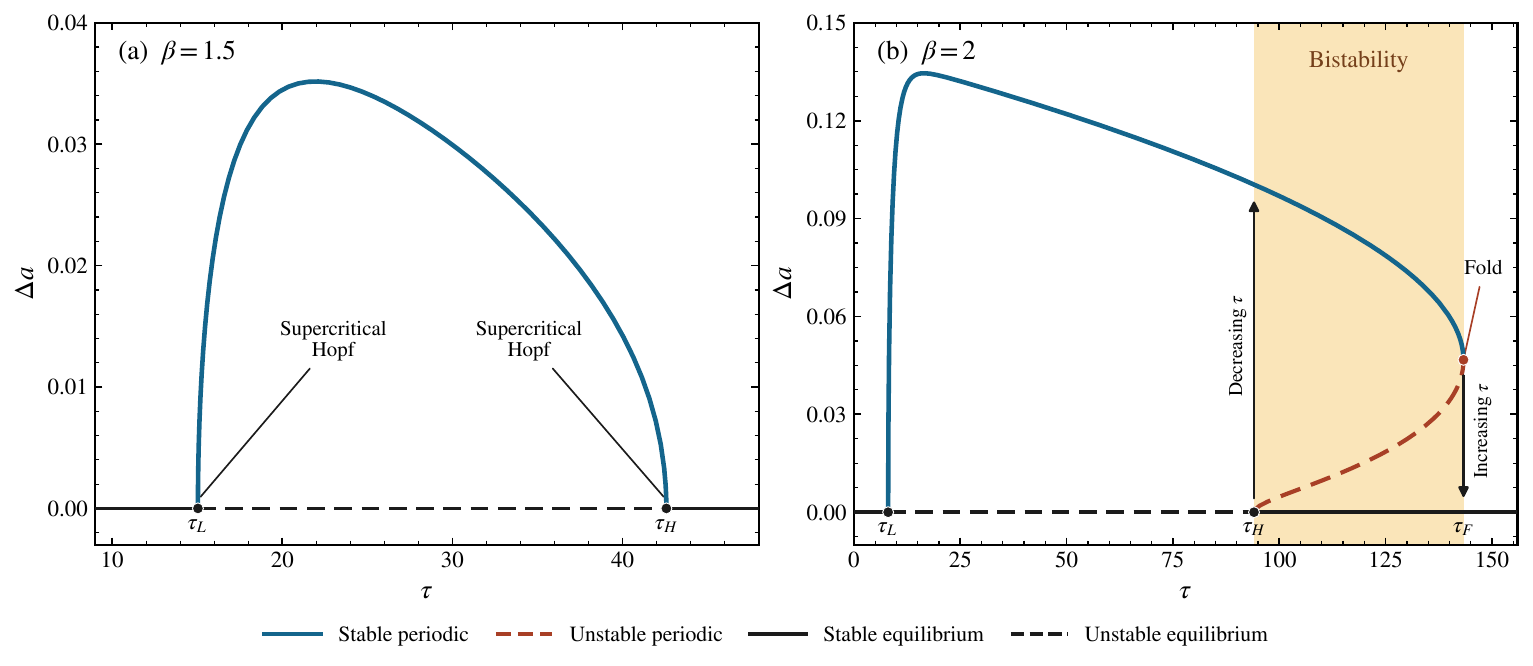}
\caption{Peak-to-peak amplitude $\Delta a$ versus rest period $\tau$ for $\alpha=0.002$ and (a) $\beta=1.5$ and (b) $\beta=2$. The black horizontal lines are the stationary solution, solid when linearly stable and dashed when unstable. The blue solid and red dashed curves represent the stable and unstable primary periodic branches, respectively, calculated by continuation of the nonlinear Fourier equations. The two Hopf delays are denoted by $\tau_L$ and $\tau_H$. In (b), $\tau_F$ is the fold of cycles, the shaded interval indicates coexistence, and the arrows denote jumps in quasi-static sweeps of $\tau$ along the two attracting branches.}
\label{fig:branches}
\end{figure}

For purposes of visualization, we use the peak-to-peak amplitude
\begin{equation}
\Delta a=\max_t a(t)-\min_t a(t)
\label{eq:deltaa}
\end{equation}
as the order parameter. In the small-amplitude limit $\Delta a=4r+O(r^2)$. We compute the periodic branches in Fig.~\ref{fig:branches} by pseudo-arclength continuation of Eq.~(\ref{eq:fourier}), with fold refinement using the fixed-$r$ representation. The stability of the periodic solutions is tested at representative points by calculating the dominant nontrivial Floquet multipliers from the linear variational equation along a computed orbit (see \ref{app:numerical}).

At $\beta=1.5<\beta_B$, both the lower- and upper-delay Hopf bifurcations are supercritical. The periodic solution emerges continuously at $\tau_L=15.042690$ and vanishes continuously at $\tau_H=42.574677$ [Fig.~\ref{fig:branches}(a)]. Thus, the system undergoes reentrant behavior: the synchronized periodic phase occurs for an intermediate range of rest periods. A delay too short for appreciable refractory depletion or too long to sustain a sufficiently strong effective activation feedback favors stationary activity.

For $\beta=2>\beta_B$ [Fig.~\ref{fig:branches}(b)], the lower-delay Hopf bifurcation at $\tau_L=8.044855$ is still supercritical. The upper-delay bifurcation at $\tau_H=94.057970$ is now subcritical. The periodic attractor persists up to the fold at $\tau_F=143.306511$. At the upper Hopf boundary the stable periodic orbit has the finite amplitude $\Delta a\simeq0.10044$ and the amplitude at the fold is $\Delta a\simeq0.04671$. Decreasing $\tau$ sufficiently slowly from the stationary region on the right of the diagram results in a loss of stability of the stationary solution at $\tau_H$ and a jump to finite-amplitude periodic activity (in the presence of a small perturbation). Conversely, increasing $\tau$ along the periodic branch leads to a jump to stationary activity at $\tau_F$. The two discontinuities correspond to different limits of metastability of the attracting branches. Thus the dashed subcritical Hopf line in Fig.~\ref{fig:phase} is the stationary-branch instability boundary, while the red fold line is the periodic-branch disappearance boundary; neither alone is a unique history-independent coexistence transition line. The area between them is a region of hysteresis.

\subsection{Dynamical coexistence}

The coexistence of stationary and periodic activity is not a consequence of slow passage through a single attractor. To demonstrate the role of the initial history, we select $\beta=2$, $\alpha=0.002$ and $\tau=118$, a point well inside the bistable region. At these parameters the equilibrium value is $a^*=0.00491234$. Let $a_U(t)$ be the unstable periodic solution found by continuation. We construct the two initial histories
\begin{equation}
a_{\eta}(t)=a^*+(1+\eta)[a_U(t)-a^*],
\quad -\tau\leq t\leq0,
\label{eq:history}
\end{equation}
with $\eta=\pm0.1$. We fix the phase of $a_U$ at a rising crossing of $a^*$, so that both histories have exactly the same initial value $a_{\eta}(0)=a^*$. The two refractory fractions are initialized consistently using Eq.~(\ref{eq:refractory}).

\begin{figure}[tbp]
\centering
\includegraphics[width=\linewidth]{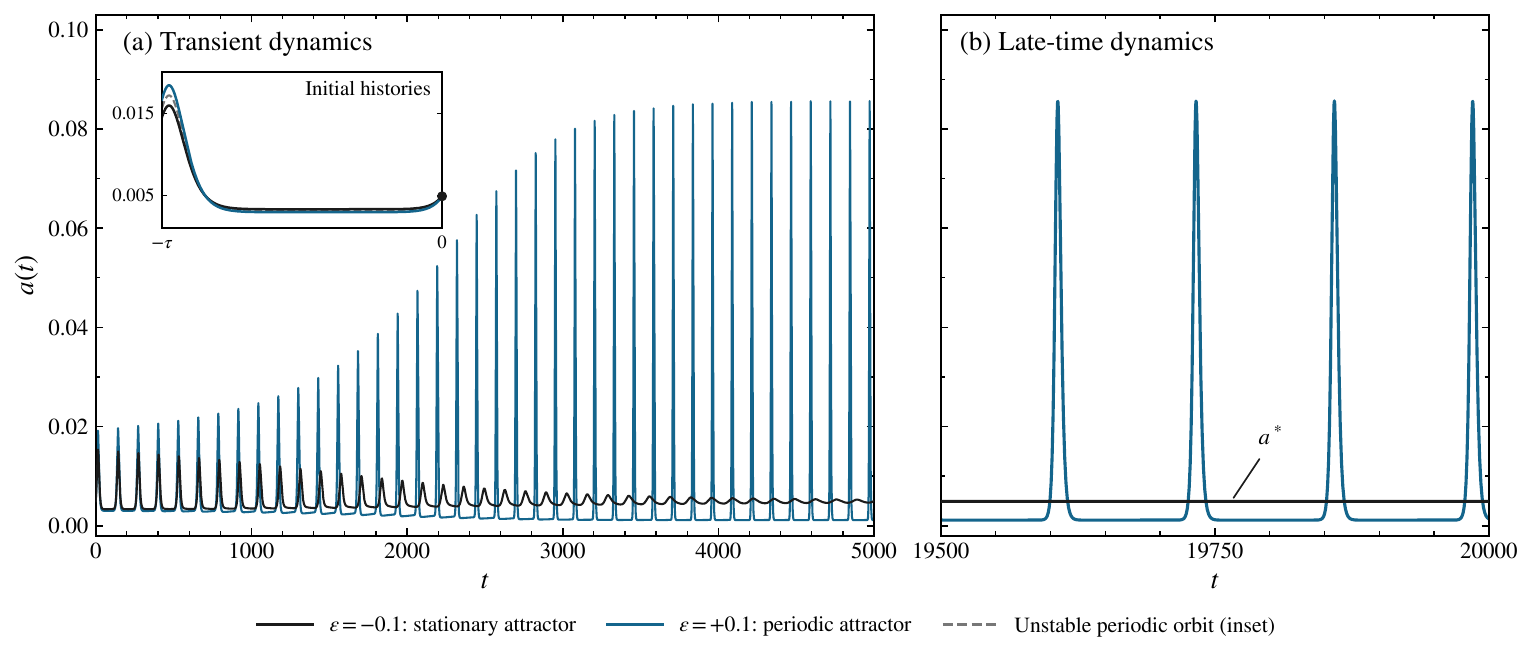}
\caption{Coexistence of stationary and periodic activity for $\alpha=0.002$, $\beta=2$, and $\tau=118$. (a) Evolution from the initial histories of Eq.~(\ref{eq:history}) with $\eta=-0.1$ (black) and $\eta=0.1$ (blue). The inset shows the histories, together with the unstable periodic solution (gray dashed); both histories end at $a(0)=a^*$. (b) Late-time dynamics showing the distinct attractors. Both trajectories are obtained by integration of Eq.~(\ref{eq:scalar}) with $8000$ integration steps per rest period.}
\label{fig:trajectories}
\end{figure}

The two time series are shown in Fig.~\ref{fig:trajectories}. Reducing the amplitude of the unstable orbit leads to gradual decay of the oscillations to the stationary solution, whereas increasing it leads to growth and ultimately to large-amplitude activity bursts. The asymptotic active fractions on the attracting periodic orbit range from approximately $0.001114$ to $0.08568$, in agreement with the independent periodic-orbit calculation. Reducing the integration step by a factor of two leaves the qualitative outcome and these amplitudes essentially unchanged. This example provides direct evidence for bistability and explains why the same set of control parameters may yield distinct long-time patterns. The unstable orbit acts as a separator along the family of histories considered here. A global determination of the basin boundaries in history space is not needed for the present analysis.

\section{Critical scaling of the oscillation amplitude}
\label{sec:critical}

Setting $\dot\rho=0$ in Eq.~\eqref{eq:amplitude} and using $r\sim\rho_*$ for a small-amplitude periodic orbit yields two different amplitude scaling laws. At an ordinary supercritical Hopf bifurcation ($g<0$) the stable periodic orbit obeys
\begin{equation}
r\sim\left(\frac{u}{-g}\right)^{1/2},\qquad u\to0^+ .
\label{eq:hopfscale}
\end{equation}
At the Bautin point, with the second parameter held at its critical value and the critical pair approaching the imaginary axis from the unstable side, the cubic term vanishes at criticality and
\begin{equation}
r\sim\left(\frac{u}{-h_B}\right)^{1/4}.
\label{eq:bautinscale}
\end{equation}
The use of the actual eigenvalue real part $u$, rather than the distance to the bifurcation measured in terms of a bare control parameter, allows the leading prefactors to be directly predicted from Eqs.~(\ref{eq:cubic}) and (\ref{eq:c5}). In particular, at the upper Hopf boundary for $\beta=1.5$ we find $-g=42.45229490$, whereas at $B$ we use the value of $-h_B$ in Eq.~(\ref{eq:hB}).

\begin{figure}[tbp]
\centering
\includegraphics[width=\linewidth]{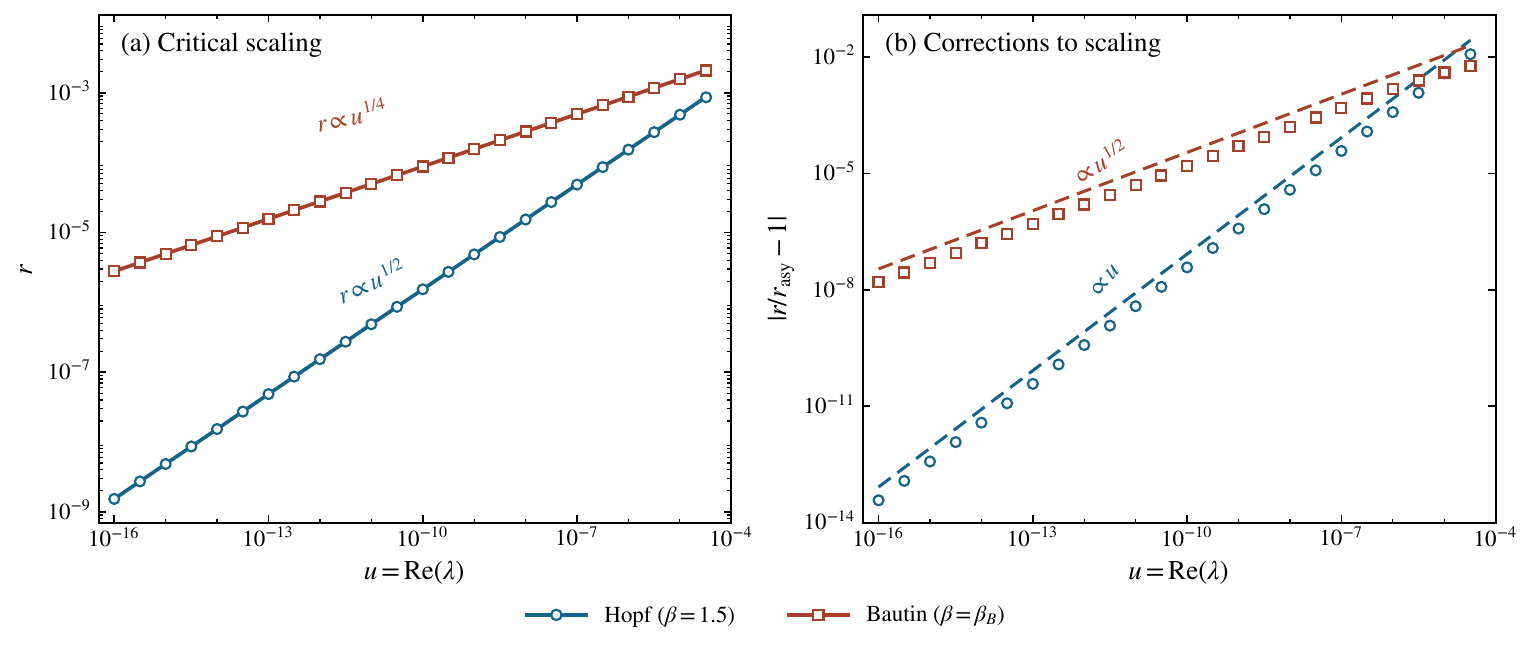}
\caption{Critical scaling of the first Fourier coefficient $r$ at the upper supercritical Hopf bifurcation ($\beta=1.5$) and the Bautin point ($\beta=\beta_B$) for $\alpha=0.002$. (a) Amplitude as a function of the real part $u$ of the critical eigenvalue. The solid lines are the parameter-free predictions of Eqs.~(\ref{eq:hopfscale}) and (\ref{eq:bautinscale}); symbols are the full nonlinear periodic solutions. (b) Relative deviation from the predicted asymptotic amplitude $r_{\rm asy}$. The dashed guides have slopes $1$ (ordinary Hopf) and $1/2$ (Bautin) and are offset vertically for clarity.}
\label{fig:critical}
\end{figure}

Figure~\ref{fig:critical}(a) shows the result of a stringent numerical test of these predictions. For each prescribed $r$ we solve Eq.~(\ref{eq:fourier}) at fixed $\beta$ using high-precision arithmetic, determine the resulting delay and frequency, and independently solve the unsquared characteristic equation for the eigenvalue $\lambda$ near $\ii\omega$. This procedure avoids assuming a linear relation between $u$ and the delay and, crucially, does not infer $u$ from the amplitude law itself. The numerical data cover about eleven orders of magnitude in $u$, down to values of order $10^{-16}$. The solid curves are the asymptotic predictions with no adjustable parameters.

An additional check is provided by the corrections to the leading power laws [Fig.~\ref{fig:critical}(b)]. The expansion of $u$ in the squared amplitude at a nondegenerate supercritical Hopf bifurcation has the structure $u=(-g)r^2+O(r^4)$. Hence the relative deviation from Eq.~(\ref{eq:hopfscale}) is $O(u)$. At the Bautin point the expansion is $u=(-h_B)r^4+O(r^6)$ along the path of fixed $\beta=\beta_B$, giving corrections of order $u^{1/2}$. The numerical data are consistent with these two correction exponents. In particular, a small deviation of $\beta$ from $\beta_B$ would eventually restore a nonzero cubic term and change the asymptotic scaling. The numerical verification of Eq.~(\ref{eq:bautinscale}) over the displayed range therefore also tests the accuracy of the calculated generalized Hopf point.

\section{Weak-spontaneous-activation limit}
\label{sec:universal}

We now determine how the nonlinear phase diagram changes in the limit $\alpha\to0^+$ near the epidemic threshold. Equations~(\ref{eq:sirs_asymptotic}) and (\ref{eq:upper_sirs}) show that the lower and upper primary Hopf delays scale as $(\beta-1)^{-1}$ and $(\beta-1)\alpha^{-2/3}$, respectively, in their distinct asymptotic regimes. These laws suggest a crossover when $\beta-1$ is of order $\alpha^{1/3}$. Equivalently, balancing $2q$ with $(\alpha/q)^2$ in the Hopf frequency of Eq.~(\ref{eq:hopf}) gives $q=O(\alpha^{2/3})$ and $\omega=O(\alpha^{1/3})$. We examine the full nonlinear dynamics on these scales, rather than a small-amplitude approximation to either Hopf boundary. Introduce
\begin{equation}
\begin{aligned}
\epsilon&=\alpha^{1/3}, & T&=\epsilon\tau,\\
b&=(\beta-1)/\epsilon, & y&=a/\epsilon^2,\\
\sigma&=\epsilon t .
\end{aligned}
\label{eq:rescalings}
\end{equation}
Substitution in Eq.~(\ref{eq:scalar}) gives the exact rescaled equation
\begin{equation}
\begin{aligned}
\frac{dy}{d\sigma}={}&1+by-
[\epsilon+(1+\epsilon b)y(\sigma)]\nonumber\\
&\times\left[\epsilon y(\sigma)+\int_0^T y(\sigma-v)\,dv\right].
\end{aligned}
\label{eq:rescaledexact}
\end{equation}
No approximation has yet been made. Holding $b$ and $T$ finite and letting $\epsilon\to0$ yields the limiting nonlinear equation
\begin{equation}
\frac{dy}{d\sigma}=1+by(\sigma)-
y(\sigma)\int_0^T y(\sigma-v)\,dv.
\label{eq:universal}
\end{equation}
In contrast to a Hopf normal form, Eq.~(\ref{eq:universal}) retains the full nonlinear delayed feedback and can describe finite-amplitude oscillations in the scaled variables. The limit differs from setting $\alpha=0$ at fixed $\tau$ and $\beta$ in Eq.~(\ref{eq:scalar}). It describes a joint limit in which the slow collective time scale diverges as the typical activity decreases. A useful alternative scaling makes the connection to the SIRS model explicit. For $\delta=\beta-1>0$, set
\begin{equation}
A=\frac{\alpha}{\delta^3},\qquad
\Theta=\delta\tau,\qquad
Y=\frac{a}{\delta^2},\qquad \zeta=\delta t .
\label{eq:sirs_crossover}
\end{equation}
Substitution in the full Eq.~(\ref{eq:scalar}) gives
\begin{equation}
\begin{aligned}
\frac{dY}{d\zeta}={}&A+Y-
[\delta A+(1+\delta)Y]\\
&\times\left[\delta Y+\int_0^\Theta Y(\zeta-v)\,dv\right].
\end{aligned}
\label{eq:sirs_crossover_exact}
\end{equation}
Consequently, in the limit $\delta\to0^+$ at fixed $A$ and $\Theta$,
\begin{equation}
\frac{dY}{d\zeta}=A+Y(\zeta)\left[1-\int_0^\Theta Y(\zeta-v)\,dv\right].
\label{eq:sirs_crossover_limit}
\end{equation}
For $A>0$ this is precisely Eq.~(\ref{eq:universal}) written with $Y=y/b^2$, $\zeta=b\sigma$, $\Theta=bT$, and $A=b^{-3}$. In contrast to the $\alpha$-based scaling, Eq.~(\ref{eq:sirs_crossover_limit}) also has a regular zero-source limit $A=0$ at fixed $\Theta$. This is the near-threshold SIRS equation, with positive endemic equilibrium $Y^*=1/\Theta$ and absorbing state $Y=0$. It has a primary Hopf bifurcation at $\Theta=\pi^2/2$, with frequency $2/\pi$ in the $\zeta$ time unit, in agreement with Eq.~(\ref{eq:sirs_asymptotic}). The cubic coefficient at this point can be obtained in closed form from Eq.~(\ref{eq:cubic}), using $K(\Lambda)=(1-e^{-\Lambda\Theta})/\Lambda$, $q=Y^*=2/\pi^2$, $d=0$ and unit quadratic coupling. At the critical frequency $K_1=-\ii\pi$, $K_2=0$, $h_0=0$, $h_2=\pi^2/4$ and $D'(\ell)=2+\ii\pi/2$. Thus, in the first-Fourier-coefficient normalization of the scaled activity $Y$,
\begin{equation}
g_{\rm SIRS}=-\frac{\pi^4}{2(16+\pi^2)}<0 .
\label{eq:sirs_g}
\end{equation}
This confirms explicitly the supercritical nature of the epidemic Hopf bifurcation in the near-threshold limit. The ratio $\alpha/(\beta-1)^3$ is therefore the crossover parameter controlling the perturbation of the near-threshold SIRS dynamics by spontaneous activation.

For completeness, the rescaled characteristic equation and nonlinear continuation can be derived using the same approach as before. Let $Q=q/\epsilon^2$, $\kappa=1+\epsilon b$, and $y^*=(Q-\epsilon)/\kappa$. Equation~(\ref{eq:betaq}) becomes
\begin{equation}
b=(Q-\epsilon)(T+\epsilon)-1/Q.
\label{eq:bQ}
\end{equation}
The perturbation $w=y-y^*$ obeys
\begin{equation}
\frac{dw}{d\sigma}=-\frac{w}{Q}-Q\mathcal H_\epsilon w-\kappa w\mathcal H_\epsilon w,
\quad
\mathcal H_\epsilon w=\epsilon w+\int_0^T w(\sigma-v)\,dv.
\label{eq:scaledpert}
\end{equation}
The rescaled characteristic function has the form
\begin{equation}
\mathcal D_\epsilon(\Lambda)=\Lambda+1/Q+Q\left[\epsilon+\frac{1-e^{-\Lambda T}}{\Lambda}\right].
\label{eq:scaledD}
\end{equation}
The first Hopf branch is written parametrically as
\begin{equation}
\begin{aligned}
\varpi^2&=2Q-(1/Q+\epsilon Q)^2,\\
T_H(Q)&=\frac{2\pi-2\arctan[\varpi/(1/Q+\epsilon Q)]}{\varpi},\\
b_H(Q)&=(Q-\epsilon)[T_H(Q)+\epsilon]-1/Q.
\end{aligned}
\label{eq:scaledHopf}
\end{equation}
The limiting branch is obtained by setting $\epsilon=0$ in these expressions. Its two portions at large $b$ connect to the distinct epidemic-limit asymptotics found above. For the lower-delay side, $Q\to\infty$, $T_L\sim\pi/\sqrt{2Q}$ and $b\sim\pi\sqrt{Q/2}$; on the upper-delay side $Q\downarrow2^{-1/3}$ and $T_H\sim b/Q$. Hence
\begin{equation}
T_L(b)\sim\frac{\pi^2}{2b},\qquad
T_H(b)\sim2^{1/3}b,\qquad b\to\infty.
\label{eq:scaled_sirs_asymptotes}
\end{equation}
In the overlapping regime $\alpha^{1/3}\ll\beta-1\ll1$, these match Eqs.~(\ref{eq:sirs_asymptotic}) and (\ref{eq:upper_sirs}), respectively. In particular, the additional upper stability boundary escapes to infinity when $A\to0$ at fixed $\Theta=bT$; the SIRS model retains only its lower primary Hopf boundary. Equations~(\ref{eq:cubic}) and (\ref{eq:c5}) and the Fourier continuation method apply also to Eq.~(\ref{eq:scaledpert}), upon replacing $K$ by $\epsilon+(1-e^{-\Lambda T})/\Lambda$, $q$ by $Q$, $d$ by $1/Q$, and $\beta$ by $\kappa$.

\begin{figure}[tbp]
\centering
\includegraphics[width=\linewidth]{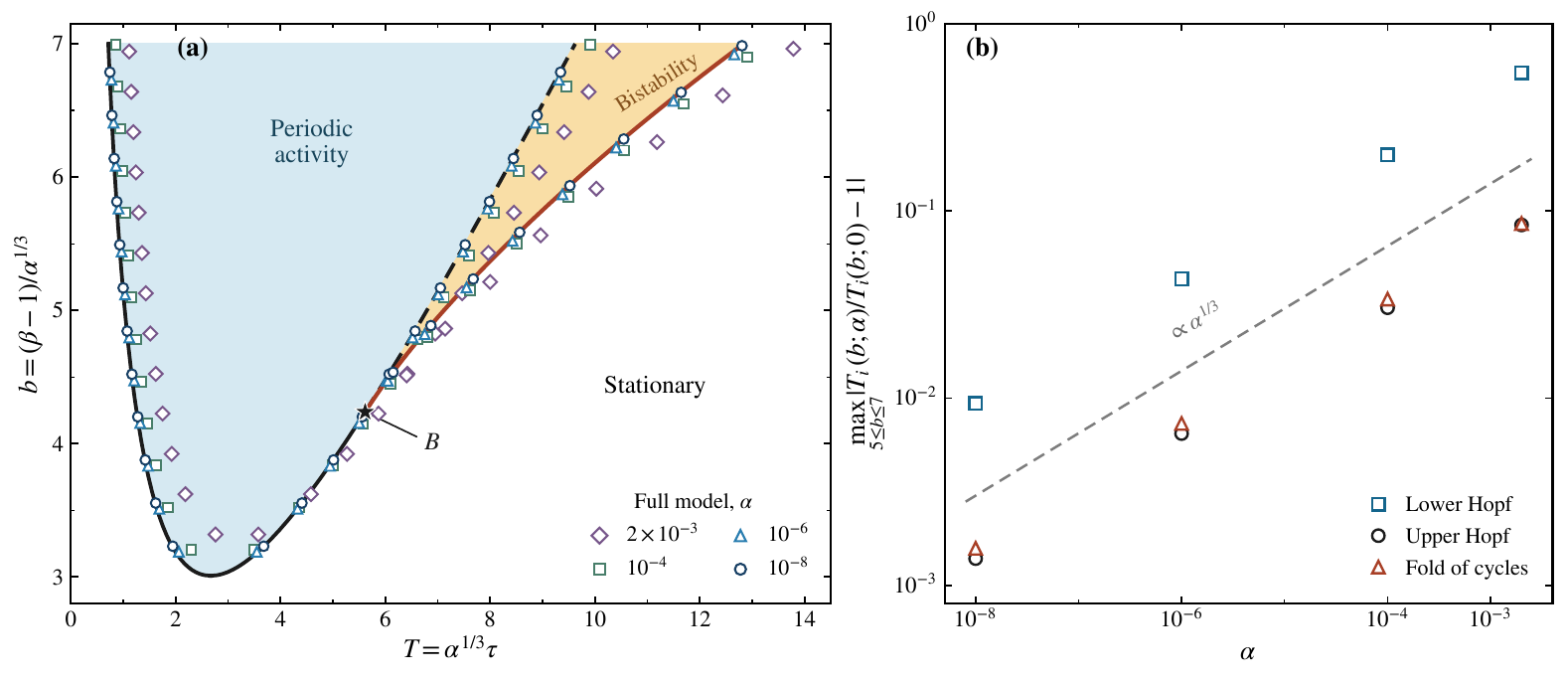}
\caption{Nonlinear phase diagram in the weak-spontaneous-activation limit. (a) Scaled coordinates $T=\alpha^{1/3}\tau$ and $b=(\beta-1)/\alpha^{1/3}$. The black solid, black dashed, and red curves are the supercritical Hopf, subcritical Hopf, and fold-of-cycles boundaries of Eq.~(\ref{eq:universal}), respectively; $B$ marks its Bautin point. Shading identifies the regions associated with the primary periodic branch of the limiting equation. Open symbols denote points on the corresponding boundaries obtained independently from the exact finite-$\alpha$ equation for the four indicated values of $\alpha$. (b) Maximum relative differences between finite-$\alpha$ and limiting delays $T_i(b;\alpha)$, estimated on a grid of $2001$ equally spaced points in $5\leq b\leq7$ for each of the three boundaries. The dashed guide has slope $1/3$ and is not a fit.}
\label{fig:universal}
\end{figure}

In the limiting equation the minimum value of $b$ for the primary Hopf instability is $b_{\min}=3.008301$, at $T=2.670297$. Its Bautin point is located at
\begin{equation}
Q_B^{(0)}=0.94330855,\qquad
T_B^{(0)}=5.61596822,\qquad
b_B^{(0)}=4.23749231 .
\label{eq:limitB}
\end{equation}
The real quintic coefficient, evaluated in the scaled variables at this point, is negative ($-0.150223$). Thus the weak-spontaneous-activation limit preserves the generalized Hopf bifurcation and the associated fold. It follows, in particular, that
\begin{equation}
\begin{aligned}
\beta_{\min}-1&\sim 3.008301\,\alpha^{1/3},\\
\beta_B-1&\sim 4.237492\,\alpha^{1/3},\\
\tau_B&\sim 5.615968\,\alpha^{-1/3}.
\end{aligned}
\label{eq:bautinweak}
\end{equation}
The first of these results describes the minimum autocatalytic rate for loss of equilibrium stability, rather than a global existence bound on periodic solutions. In the epidemic crossover variables of Eq.~(\ref{eq:sirs_crossover}), the limiting Bautin point is at $A_B=(b_B^{(0)})^{-3}\simeq0.0131424$ and $\Theta_B=b_B^{(0)}T_B^{(0)}\simeq23.7976$. Thus the change in character of the upper Hopf transition near the epidemic threshold is controlled by a spontaneous activation rate of order $(\beta-1)^3$, with a specified numerical coefficient.

Figure~\ref{fig:universal}(a) compares the full-model and limiting bifurcation boundaries. Although the Hopf collapse is already a consequence of Eq.~(\ref{eq:scaledHopf}), the convergence of the fold curve, obtained from the finite-amplitude periodic solutions of Eqs.~(\ref{eq:rescaledexact}) and (\ref{eq:universal}), is the important nonlinear result. In particular, the region of coexistence has a nonvanishing extent in the scaled $(T,b)$ plane. For each of the three boundaries, we quantify the discrepancy by the maximum of $|T_i(b;\alpha)/T_i(b;0)-1|$ on a common grid within $5\leq b\leq7$. The fold discrepancy decreases from $8.575\%$ at $\alpha=0.002$ to $0.158\%$ at $\alpha=10^{-8}$. On the three smallest values of $\alpha$, log-log fits give slopes $0.3320$, $0.3351$ and $0.3328$ for the lower Hopf, upper Hopf and fold, respectively. These are consistent with a leading correction proportional to $\epsilon=\alpha^{1/3}$ [Fig.~\ref{fig:universal}(b)], as expected from the exact equation (\ref{eq:rescaledexact}) for smooth, nondegenerate portions of the bifurcation branches. The limiting description is not a fit of the scaling variables to a particular transition.

\section{Discussion}
\label{sec:discussion}

The autocatalytic ant colony model illustrates how collective rhythms can emerge in populations of individuals that do not exhibit periodic activity in isolation. Our main finding is that the emergence and disappearance of these rhythms need not be continuous. In particular, stationary and periodic collective activity can coexist over a range of control parameters, even though the model admits a unique equilibrium. The boundaries of this coexistence region are determined by two distinct mechanisms: the loss of stability of the stationary solution and the disappearance of the periodic attractor. Consequently, the conditions required to initiate collective oscillations differ from those required to suppress them. These features cannot be inferred from the linear stability analysis of the equilibrium \cite{silveira2024,silveira2024b}.

From the perspective of ant colony dynamics, the existence of alternative attractors raises the possibility that colonies composed of individuals with identical behavioral rules may exhibit qualitatively different collective activity patterns depending on their previous experience. As illustrated in Fig.~\ref{fig:trajectories}, even initial conditions with exactly the same fraction of active workers can lead either to stationary activity or to synchronized bursts of activity. The origin of this history dependence is the refractory state, which provides the colony with a memory of its recent activity. Moreover, within the coexistence region, a suitable temporary disturbance can induce a persistent change in the collective activity of the colony, without any permanent alteration of the behavioral rules of the individuals.

This observation suggests a possible experimental signature of bistability. Rather than simply recording the spontaneous activity of an undisturbed colony, one could investigate whether a temporary stimulation of the workers produces a lasting change in their collective activity after the stimulus is removed. The distinction between a long transient and a genuine change of dynamical regime would, of course, require observations over sufficiently long periods. Although our results do not establish a functional advantage of synchronized activity, they suggest a mechanism through which colonies could switch between different collective activity patterns without modifying the underlying individual behavior.

Similar considerations apply to the epidemic interpretation of the model. Here stationary and periodic activity correspond to a constant endemic prevalence and recurrent epidemic outbreaks, respectively. The coexistence of these two regimes implies that the local stability of the endemic equilibrium is not sufficient to exclude sustained epidemic oscillations. Populations with identical transmission rates, immunity periods, and rates of infection from external sources may exhibit different long-term epidemic dynamics depending on their infection histories. In particular, a temporary perturbation may drive a population from a stationary endemic regime to a regime of recurrent outbreaks, even after the original epidemiological conditions have been restored. Hysteresis further implies that reversing a change in a control parameter that triggered recurrent outbreaks need not immediately suppress them.

A noteworthy aspect of the epidemic interpretation is the qualitative effect of infections originating from external sources. In the absence of such infections, the fixed-immunity SIRS model exhibits a supercritical primary Hopf bifurcation \cite{hethcote}. The introduction of a spontaneous activation mechanism, however weak, changes the structure of the phase diagram, giving rise to an additional stability boundary and permitting discontinuous transitions and hysteresis. The limiting phase diagram derived in Sec.~\ref{sec:universal} shows that this phenomenon persists in appropriately rescaled variables as the spontaneous activation rate vanishes. Thus, spontaneous activation is not merely a mechanism that prevents the system from reaching the absorbing inactive state: it can qualitatively change the nature of the collective dynamics.

Related transitions have been reported in models of globally coupled excitable units with nonlinear excitation rates \cite{prager}. The remarkable feature of the autocatalytic model is that coexistence emerges despite the simplicity of its activation rule and the uniqueness of its equilibrium. Delayed negative feedback and autocatalytic activation are sufficient to generate alternative attractors without invoking more elaborate interaction mechanisms.

Our analysis is restricted to the deterministic, well-mixed, infinite-population limit. In finite populations, fluctuations may induce transitions between the coexisting attractors, potentially producing intermittent episodes of synchronized activity or epidemic outbreaks. Establishing the relevance of these phenomena to actual ant colonies or epidemic systems requires empirical information on the individual transition rates and the time scales of recovery. Nevertheless, the simplicity of the model highlights a general mechanism by which collective rhythms can exhibit discontinuous transitions, hysteresis, and dependence on past activity.

\appendix

\section{Quintic coefficient at the generalized Hopf point}
\label{app:quintic}

For clarity we give the algebraic formula used to calculate the fifth-order coefficient at a zero of $\Rea C_3$. The calculation uses the formal small-amplitude fundamental balance of Eq.~(\ref{eq:fourier}) at the critical parameters, with $\ell=\ii\omega$, $D_n=D(n\ell)$, $K_n=K(n\ell)$ and $h_0,h_2$ given by Eq.~(\ref{eq:h02}). At the generalized Hopf point the real cubic coefficient vanishes, so the radial motion starts at order $\rho^5$ at criticality, while the phase has an order-$\rho^2$ frequency shift. The latter must be included in the history operator at fifth order. The expansion below computes the leading quintic solvability coefficient; it does not posit a family of nonzero periodic orbits at the fixed critical parameters. In addition to $x_1=r$, we expand
\begin{equation}
\begin{aligned}
x_0&=h_0r^2+j_0 r^4+O(r^6),\\
x_2&=h_2r^2+j_2r^4+O(r^6),\\
x_3&=h_3r^3+O(r^5),\\
\Omega&=\omega+\nu_2r^2+O(r^4),\\
\nu_2&=\Ima C_3 .
\end{aligned}
\label{eq:expansion5}
\end{equation}
The third harmonic at order $r^3$ is
\begin{equation}
h_3=-\frac{\beta(K_1+K_2)h_2}{D_3}.
\end{equation}
Define $L_n=\ii n\nu_2 K'(n\ell)$ and $L_0=0$. The zero and second harmonics of Eq.~(\ref{eq:fourier}) at order $r^4$ yield
\begin{align}
j_0={}&-\frac{\beta}{D_0}
\left[K_0h_0^2+2\Rea(K_2)|h_2|^2+2\Rea L_1\right],\\
j_2={}&-\frac{1}{D_2}\left\{2\ii\nu_2 D'(2\ell)h_2
+\beta\left[(K_0+K_2)h_0h_2\right.\right.\nonumber\\
&\left.\left.\hspace{22mm}+(K_3+\overline{K_1})h_3+L_1\right]\right\}.
\end{align}
The contribution of the quadratic nonlinearity to the fundamental harmonic at order $r^5$ is $\beta\mathcal M_5$, with
\begin{align}
\mathcal M_5={}&(K_0+K_1)j_0+(K_2+\overline{K_1})j_2\nonumber\\
&+(K_3+\overline{K_2})\overline{h_2}h_3
+L_1h_0+(L_2+\overline{L_1})h_2.
\end{align}
The second-order frequency shift also contributes the term $(\ii\nu_2)^2D''(\ell)/2$ from the expansion of the characteristic function. Resolving the fundamental solvability condition gives
\begin{equation}
C_5=-\frac{(\ii\nu_2)^2D''(\ell)/2+\beta\mathcal M_5}{D'(\ell)} .
\label{eq:c5}
\end{equation}
The real part of Eq.~(\ref{eq:c5}) is the leading quintic amplitude coefficient at the Bautin point in the first-harmonic normalization. For evaluation of these expressions one can use
\begin{align}
K'(\lambda)&=\frac{(1+\lambda\tau)e^{-\lambda\tau}-1}{\lambda^2},\\
K''(\lambda)&=\frac{2-(2+2\lambda\tau+\lambda^2\tau^2)e^{-\lambda\tau}}{\lambda^3},\\
D''(\lambda)&=qK''(\lambda).
\end{align}
These expressions are understood in their continuous limits at zero. Equations~(\ref{eq:cubic}) and (\ref{eq:c5}) do not require the differentiation of a discretized delay operator or a numerical fit of the oscillation amplitude.

\section{Numerical continuation and checks}
\label{app:numerical}

To obtain the data for Figs.~\ref{fig:phase} and \ref{fig:branches}, the truncated Eq.~(\ref{eq:fourier}) was solved using Newton-type iterations with analytic Jacobians of the finite Fourier equations. Pseudo-arclength continuation allowed the stable and unstable periodic branches to be followed through the fold. The phase was fixed by choosing $x_1$ real. The numerical fold location was refined using the extremum of $\tau$ at fixed $\beta$ and variable $r$. The harmonic truncation was $M=36$ at $\beta=1.5$ and $M=112$ at $\beta=2$ in the amplitude diagram; higher harmonics were retained adaptively for the phase diagram. The Fourier residual and magnitudes of the final harmonics were monitored in the continuation.

For representative orbits $a_P(t)=a^*+x_P(t)$, the variational equation follows directly by differentiating Eq.~(\ref{eq:pert}):
\begin{equation}
\dot \xi=-[d+\beta\mathcal H x_P(t)]\xi
-[q+\beta x_P(t)]\mathcal H\xi .
\label{eq:variational}
\end{equation}
The Floquet multipliers were approximated by the eigenvalues of the linear evolution operator over one period, using a discretized history, the trapezoidal rule for the history integral, and second-order Heun time stepping. We compared resolutions of $1024$ and $2048$ steps per rest period and excluded the phase multiplier near unity. For instance, at $\beta=2$ and $\tau\simeq117.38$ the dominant nontrivial multiplier of the stable periodic branch was $0.6873$ at the finer resolution. On the unstable branch at $\tau\simeq116.93$ the corresponding value was $1.1408$. The sign of the stability classification at the tested points was unchanged on refining the mesh. This procedure is a numerical check, not an exhaustive certification of the infinite Floquet spectrum. The time series in Fig.~\ref{fig:trajectories} were integrated with $4000$ and $8000$ steps per delay, with the latter resolution used for plotting.

For the critical amplitude calculations in Fig.~\ref{fig:critical} we used 65-digit working precision, solving the Fourier equations at prescribed amplitudes and calculating the actual critical eigenvalue from Eq.~(\ref{eq:characteristic}) independently at the resulting parameters. Increasing the truncation by six harmonics at the largest amplitudes changed the computed real part of the eigenvalue by a relative amount smaller than $2\times10^{-18}$ in both cases. For Fig.~\ref{fig:universal}, the rescaled equation was used both at finite $\epsilon$ (where it is exactly equivalent to the full model) and at $\epsilon=0$. The harmonics of the periodic solution on the fold were increased when the maximum absolute magnitude of the last eight positive Fourier coefficients exceeded $2\times10^{-8}$. Relative discrepancies in the phase boundaries were computed by monotone cubic interpolation on the common $b$ grid specified in the caption of Fig.~\ref{fig:universal}. These grid maxima are numerical estimates, not rigorous error bounds for all $b$.

\section*{Acknowledgments}

JFF is partially supported by Conselho Nacional de Desenvolvimento Cient\'{\i}fico e Tecnol\'ogico grant number 300200/2026-9.


\begin{thebibliography}{99}
\bibitem{kuramoto} Y. Kuramoto, Self-entrainment of a population of coupled non-linear oscillators, in \textit{International Symposium on Mathematical Problems in Theoretical Physics}, edited by H. Araki, Lecture Notes in Physics, Vol. 39 (Springer, Berlin, 1975), pp. 420--422.
\bibitem{strogatz} S. H. Strogatz, From Kuramoto to Crawford: Exploring the onset of synchronization in populations of coupled oscillators, Physica D \textbf{143}, 1--20 (2000).
\bibitem{franks} N. R. Franks, S. Bryant, R. Griffiths, and L. Hemerik, Synchronization of the behaviour within nests of the ant \textit{Leptothorax acervorum} (Fabricius)--I. Discovering the phenomenon and its relation to the level of starvation, Bull. Math. Biol. \textbf{52}, 597--612 (1990).
\bibitem{cole} B. J. Cole, Short-term activity cycles in ants: Generation of periodicity by worker interaction, Am. Nat. \textbf{137}, 244--259 (1991).
\bibitem{doering2022} G. N. Doering, B. Drawert, C. Lee, J. N. Pruitt, L. R. Petzold, and K. Dalnoki-Veress, Noise resistant synchronization and collective rhythm switching in a model of animal group locomotion, R. Soc. Open Sci. \textbf{9}, 211908 (2022).
\bibitem{doering2023} G. N. Doering, C. L. Lee, and K. Dalnoki-Veress, Synchronized locomotion can improve spatial accessibility inside ant colonies, Proc. R. Soc. B \textbf{290}, 20231805 (2023).
\bibitem{fontanari2025} J. F. Fontanari and P. R. A. Campos, Spatial dynamics of synchronized ants: A mobile oscillator model analysis, Physica A \textbf{679}, 130990 (2025).
\bibitem{goss} S. Goss and J. L. Deneubourg, Autocatalysis as a source of synchronised rhythmical activity in social insects, Insectes Soc. \textbf{35}, 310--315 (1988).
\bibitem{silveira2024} P. M. M. da Silveira and J. F. Fontanari, A soluble model for synchronized rhythmic activity in ant colonies, Math. Biosci. \textbf{375}, 109245 (2024).
\bibitem{silveira2024b} P. M. M. da Silveira and J. F. Fontanari, Synchronized rhythmic activity of ants with distributed rest periods, Mathematics \textbf{12}, 3893 (2024).
\bibitem{keeling2008}
M. J. Keeling and P. Rohani,
\textit{Modeling Infectious Diseases in Humans and Animals}
(Princeton University Press, Princeton, 2008).
\bibitem{hethcote} H. W. Hethcote, H. W. Stech, and P. van den Driessche, Nonlinear oscillations in epidemic models, SIAM J. Appl. Math. \textbf{40}, 1--9 (1981).
\bibitem{kuznetsov} Y. A. Kuznetsov, \textit{Elements of Applied Bifurcation Theory}, 4th ed. (Springer, Cham, 2023).
\bibitem{goncalves} S. Gon\c{c}alves, G. Abramson, and M. F. C. Gomes, Oscillations in SIRS model with distributed delays, Eur. Phys. J. B \textbf{81}, 363--371 (2011).
\bibitem{wood} K. Wood, C. Van den Broeck, R. Kawai, and K. Lindenberg, Universality of synchrony: Critical behavior in a discrete model of stochastic phase-coupled oscillators, Phys. Rev. Lett. \textbf{96}, 145701 (2006).
\bibitem{prager} T. Prager, M. Falcke, L. Schimansky-Geier, and M. A. Zaks, Non-Markovian approach to globally coupled excitable systems, Phys. Rev. E \textbf{76}, 011118 (2007).
\bibitem{ahlfors1979}
L.~V. Ahlfors, \emph{Complex Analysis}, 3rd ed. (McGraw-Hill, New York, 1979).
\bibitem{hale} J. K. Hale and S. M. Verduyn Lunel, \textit{Introduction to Functional Differential Equations} (Springer, New York, 1993).
\end{thebibliography}
\end{document}